\documentclass[sigconf]{acmart}

\usepackage[english]{babel}
\usepackage{blindtext}
\usepackage{graphicx}
\usepackage{subcaption}

\copyrightyear{2025}
\acmYear{2025}
\setcopyright{acmlicensed}\acmConference[EMS '25]{3rd Workshop on Emerging Multimedia Systems }{September 8--11, 2025}{Coimbra, Portugal}
\acmBooktitle{3rd Workshop on Emerging Multimedia Systems (EMS '25), September 8--11, 2025, Coimbra, Portugal}
\acmDOI{10.1145/3746441.3748229}
\acmISBN{979-8-4007-2061-1/2025/09}

\usepackage{balance}
\begin{document}
\title[CROSS: A Dual-Sided Multipath Scheduling Framework]{CROSS: A Dual-Sided Scheduling Framework for Efficient Multipath Video Streaming}

\author{Bowen Hu}
\authornote{Hu and Cao's work was done during internship at ByteDance.}
\affiliation{
  \institution{Renmin University of China}
  \institution{ByteDance}
}

\author{Tong Li}
\authornote{Tong Li is the corresponding author (tong.li@ruc.edu.cn)}
\affiliation{
  \institution{Renmin University of China}
}

\author{Chunyu Qiao}
\affiliation{
  \institution{ByteDance}
}

\author{Jingkun Cao}
\authornotemark[1]
\affiliation{
  \institution{Renmin University of China}
  \institution{ByteDance}
}

 \renewcommand{\shortauthors}{Bowen Hu et al.}

\begin{abstract}
Emerging video applications require more bandwidth than single-path transmission can deliver reliably. Multipath transmission aggregates bandwidth across multiple network paths, yet introduces packet reordering caused by data and ACK path heterogeneities. We propose CROSS, a dual-sided scheduling framework for efficient multipath video streaming. CROSS features \textit{(a)} client-driven data scheduler that assigns parallel requests to dedicated paths to mitigate reordering and when bandwidth is insufficient, falls back to minRTT scheduling and \textit{(b)} link-state-aware ACK scheduler that intelligently routes ACK traffic via two-stage scoring. Implemented atop XQUIC and evaluated with real‐world network traces, CROSS increases transport throughput by up to 38\%, boosts cached data by up to 24\%, and reduces rebuffering time by as much as 52\% across diverse network conditions.
\end{abstract}



\maketitle

\begingroup
\linespread{0.93}\selectfont
\setlength{\emergencystretch}{1em}
\setlength{\abovedisplayskip}{5pt plus 2pt minus 1pt}
\setlength{\belowdisplayskip}{5pt plus 2pt minus 1pt}
\setlength{\abovedisplayshortskip}{2pt plus 1pt}
\setlength{\belowdisplayshortskip}{3pt plus 1pt}
\section{Introduction}

With the increasing popularity of 4K/8K ultra-high-definition (UHD) videos and immersive applications such as virtual and augmented reality (VR/AR), single-path transmission is becoming insufficient to meet the growing bandwidth demands. For instance, 4K video streaming typically requires up to 100~Mbps\cite{zhang2024quic}. To meet such bandwidth demands, multipath transport protocols—MPTCP\cite{RFC8684} and MPQUIC\cite{de2017multipath}—are now deployed in production, powering Apple Siri\cite{apple-mptcp}, Huawei LinkTurbo\cite{huawei2025}, and Alibaba’s live-streaming platforms\cite{zheng2021xlink}.

While multipath transmission enhances available bandwidth, it introduces extra challenges. Due to the heterogeneity across different paths in terms of bandwidth, latency, and link type, packets sent simultaneously over multiple paths often arrive \emph{out-of-order} at the receiver, thereby severely degrading throughput. As a result, mitigating packet reordering is the key goal of multipath scheduling. Existing schedulers\cite{ferlin2016blest, guo2017accelerating, lim2017ecf, sarwar2013mitigating, shi2018stms, lv2024chorus} primarily focus on sender-side data scheduling to mitigate this reordering. However, we argue that data scheduling alone is \emph{insufficient}. To fully address the performance issues in multipath transmission, it is essential to jointly consider both data and ACK scheduling.

In multipath transmission, data and ACK path heterogeneity introduce distinct yet interconnected bottlenecks. \textit{(a)} On the data path, bandwidth and latency mismatches across paths lead to out-of-order arrivals, which block in-order delivery and stall flow control. \textit{(b)} On the ACK path, contention (e.g., on Wi-Fi) and bandwidth asymmetry (e.g., on LTE) cause delayed data arrival and feedback, which further exacerbate the packet reordering rate. These challenges on both side highlight the necessity of jointly optimizing data and ACK scheduling—what we refer to as \emph{dual-sided scheduling}—to fully realize multipath transmission efficiency.

We present \textbf{CROSS}, a dual-sided multipath scheduling framework for high-bandwidth video streaming. It unifies two complementary components: \textit{(a) Client-Driven Data Scheduler}: the receiver sends parallel HTTP requests, each fixed to a single path to eliminate cross-path reordering; when the chosen path under-delivers, a QoE-driven fallback temporarily relaxes this binding to avoid stalls. \textit{(b) Link-State-Aware ACK Scheduler}: ACKs are steered by a two-stage path score—baseline QoS (bandwidth, latency, loss rate) refined by link characteristics (Wi-Fi contention, LTE uplink bottleneck)—to avoid feedback congestion. By jointly optimizing data and ACK scheduling, CROSS enables efficient multipath transmission in dynamic and heterogeneous environments, significantly enhancing throughput and QoE.

We implement CROSS atop the open-source MPQUIC stack \texttt{XQUIC}\cite{xquic}, extending both the sender and receiver logic. For evaluation, we integrate CROSS with the \texttt{mpshell} emulator~\cite{mpshell} and test it using diverse real-world Wi-Fi and LTE traces. Extensive experiments show that CROSS significantly improves transport throughput by up to 38\% and video QoE by up to 24\% and 52\% under diverse network conditions.

\section{Motivation}

Multipath transmission faces the following two challenges:

\noindent \textbf{Challenge 1: Data path heterogeneity causes reordering and throughput degradation.}
In multipath transmission, heterogeneity across paths often results in out-of-order packet arrivals. As illustrated in Fig.\ref{fig:fig1}, Path~1 and Path~2 have RTTs of 10ms and 100ms, respectively. When packets 1, 2, 5, 6 and 7 are scheduled on the faster path (Path~1) and packets 3 and 4 are scheduled on the slower path (Path~2), packets 3 and 4 arrive late and cannot be delivered in order, causing packet reordering. Such reordering not only stalls timely data delivery to the application, but also limits the growth of the flow control window, ultimately degrading throughput.

\begin{figure}
    \centering
    \includegraphics[width=0.7\linewidth]{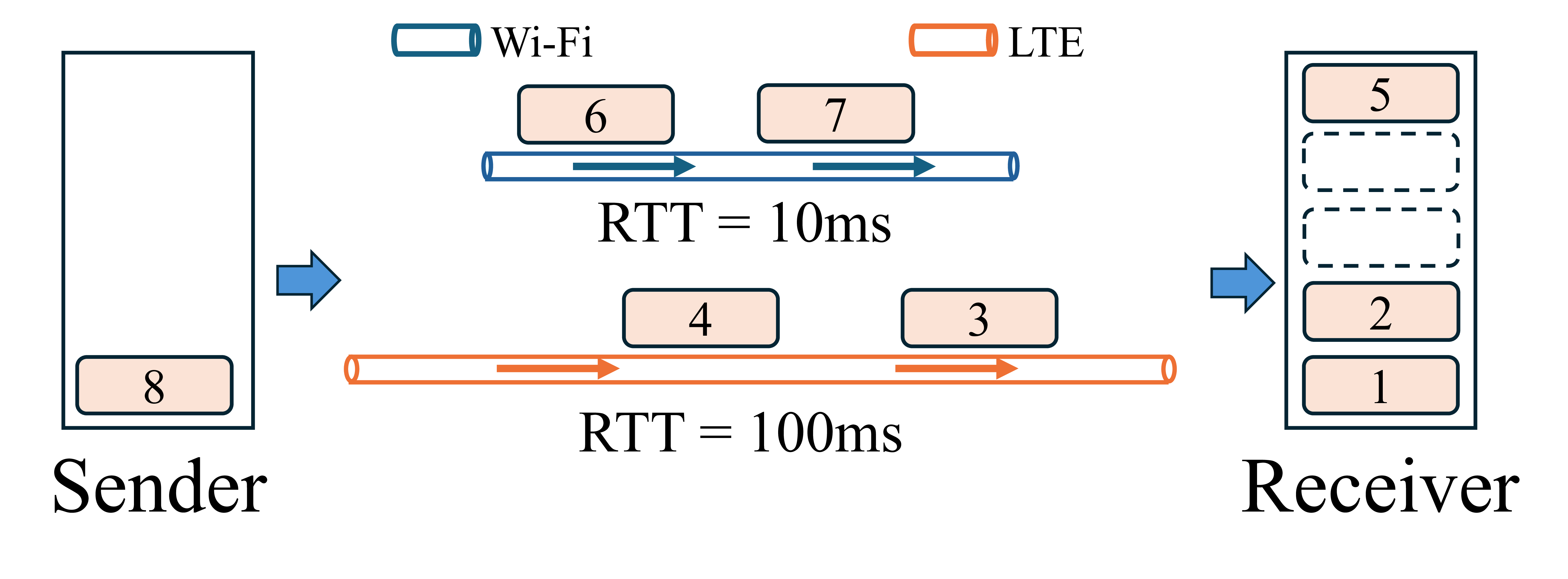}
    \caption{An example of out-of-order delivery}
    \label{fig:fig1}
\end{figure}

\noindent \textbf{Challenge 2: ACK path heterogeneity causes ACK bottlenecks, further degrading throughput.}
Imbalanced ACK traffic across heterogeneous paths might introduce ACK bottlenecks, indirectly constraining data transmission. \textit{(a)} In contention-based links such as Wi-Fi, where uplink and downlink share the same wireless medium, excessive ACK transmissions compete directly with data transmissions for limited channel resources, thereby reducing throughput. As shown in Fig.~\ref{fig:fig2a}, our iperf3-based emulation of Wi-Fi reveals that increasing ACK traffic decreases data throughput. Fig.~\ref{fig:fig2b} demonstrates such a case, when both data packets (e.g., packet 4) and a burst of ACKs (ACK for packets 1, 2, 3 and 5) are transmitted concurrently over the Wi-Fi link, they compete for the same channel, leading to queue buildup and RTT increase. \textit{(b)} In asymmetric links such as LTE, uplink bandwidth is typically much lower than downlink. Scheduling a large number of ACKs through such constrained paths leads to ACK path congestion and delayed feedback. As shown in Fig.~\ref{fig:fig3a}, analysis of real-world LTE traces based on mahimahi\cite{mahimahi-traces} reveals that in more than 10\% of samples, downlink bandwidth exceeds uplink bandwidth by at least 10×. Fig.\ref{fig:fig3b} demonstrates such a case: the Wi-Fi link provides 100Mbps bandwidth, while the LTE link offers 10Mbps for data and only 1Mbps for ACKs. A burst of ACKs, all routed through the LTE path, leads to ACK path congestion, preventing the sender from promptly detecting packet losses (e.g., packet 4), thereby delaying loss recovery.

In summary, both data and ACK path heterogeneity in multipath transmission lead to reordering, collectively degrading transport throughput. To maintain efficient transport, dual-sided scheduling is essential.

\begin{figure}[htbp]
\centering

\begin{subfigure}[t]{0.34\linewidth}
    \centering
    \includegraphics[width=\linewidth]{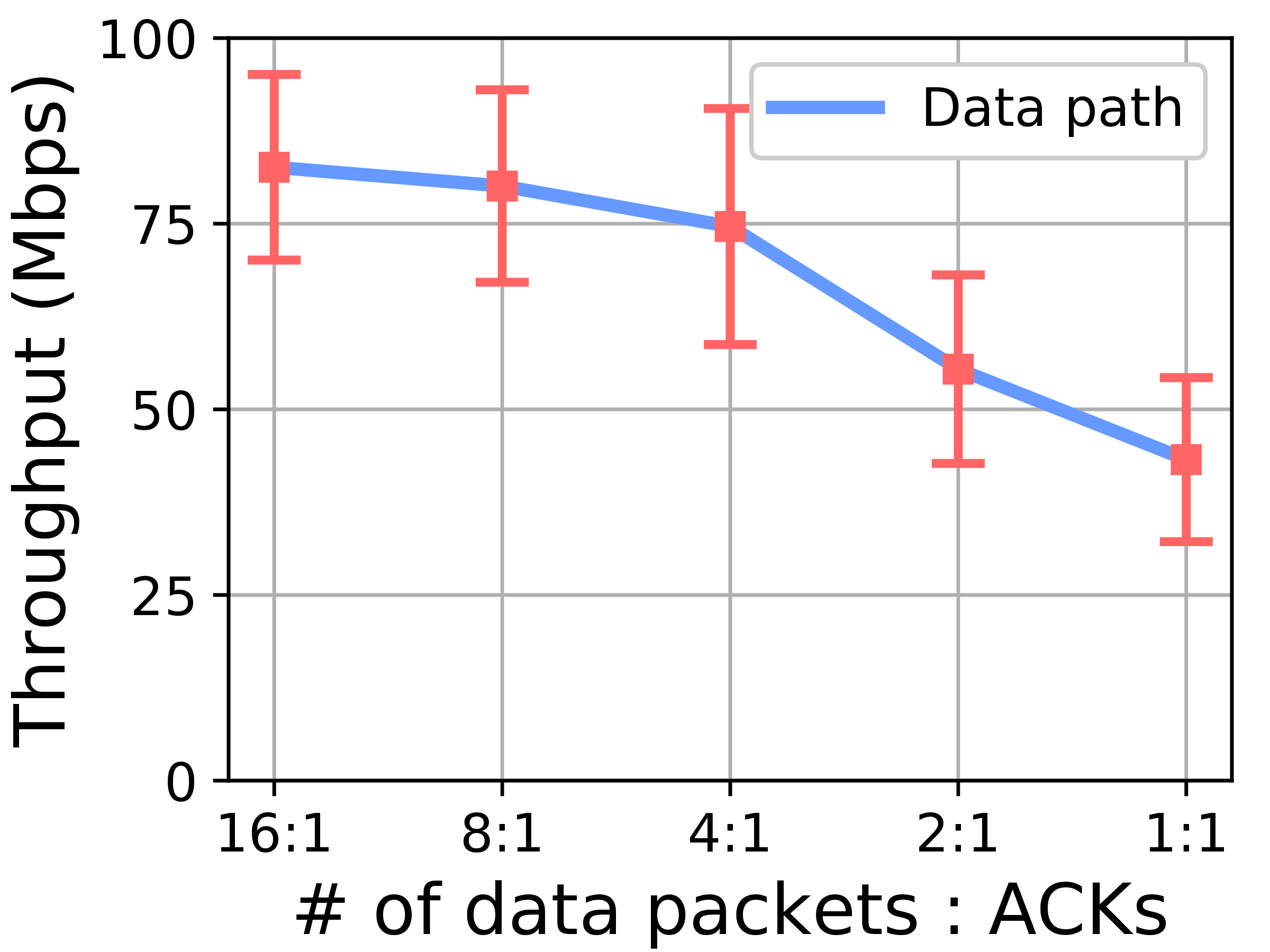}
    \caption{Contention in Wi-Fi Links.}
    \label{fig:fig2a}
\end{subfigure}
\hfill
\begin{subfigure}[t]{0.6\linewidth}
    \centering
    \includegraphics[width=\linewidth]{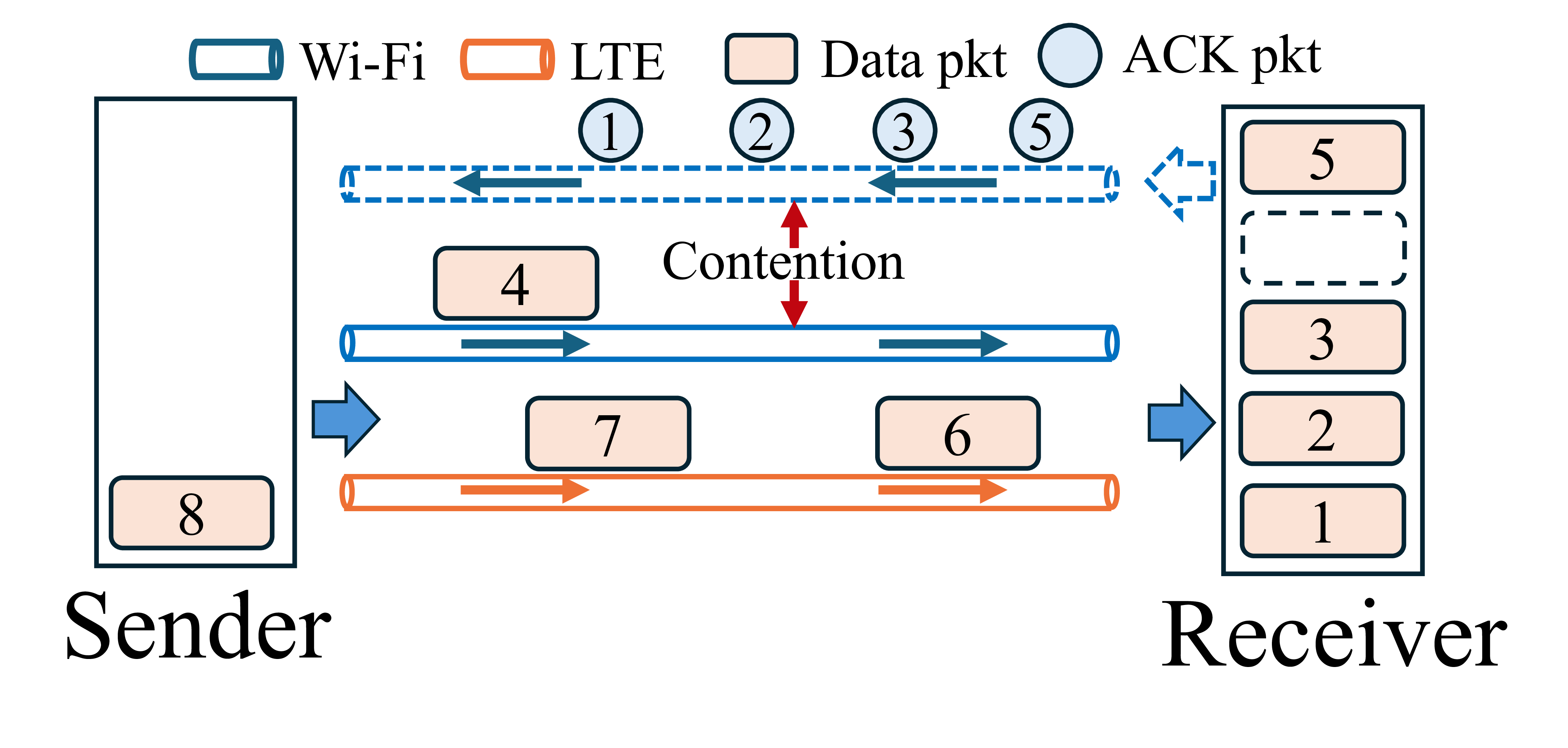}
    \caption{ACKs compete with data for channel access on Wi-Fi.}
    \label{fig:fig2b}
\end{subfigure}
\caption{ACK bottlenecks caused by Wi-Fi}
\label{fig:fig2}
\end{figure}

\begin{figure}[htbp]
\centering

\begin{subfigure}[t]{0.34\linewidth}
    \centering
    \includegraphics[width=\linewidth]{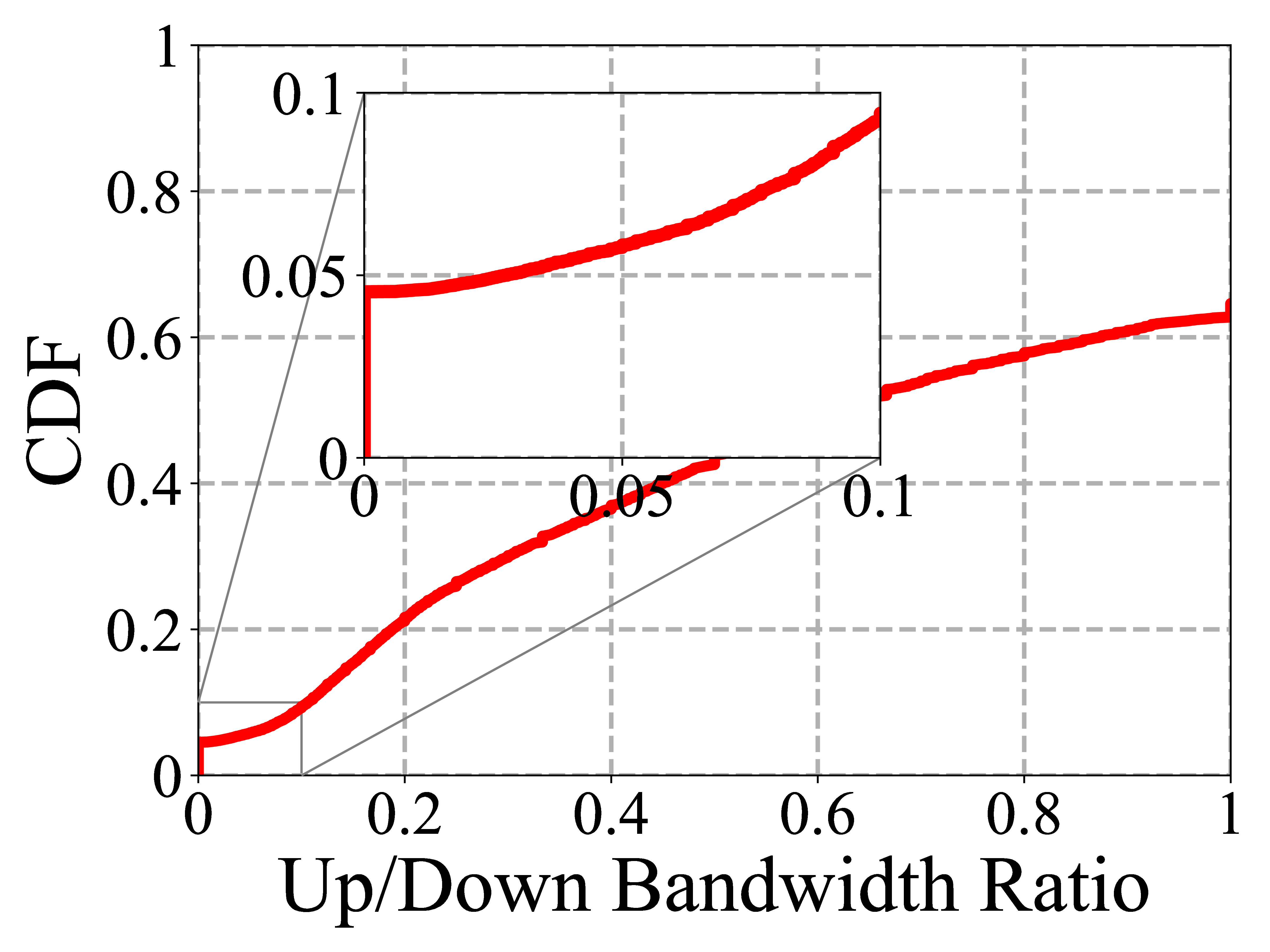}
    \caption{Asymmetry in LTE Links.}
    \label{fig:fig3a}
\end{subfigure}
\hfill
\begin{subfigure}[t]{0.6\linewidth}
    \centering
    \includegraphics[width=\linewidth]{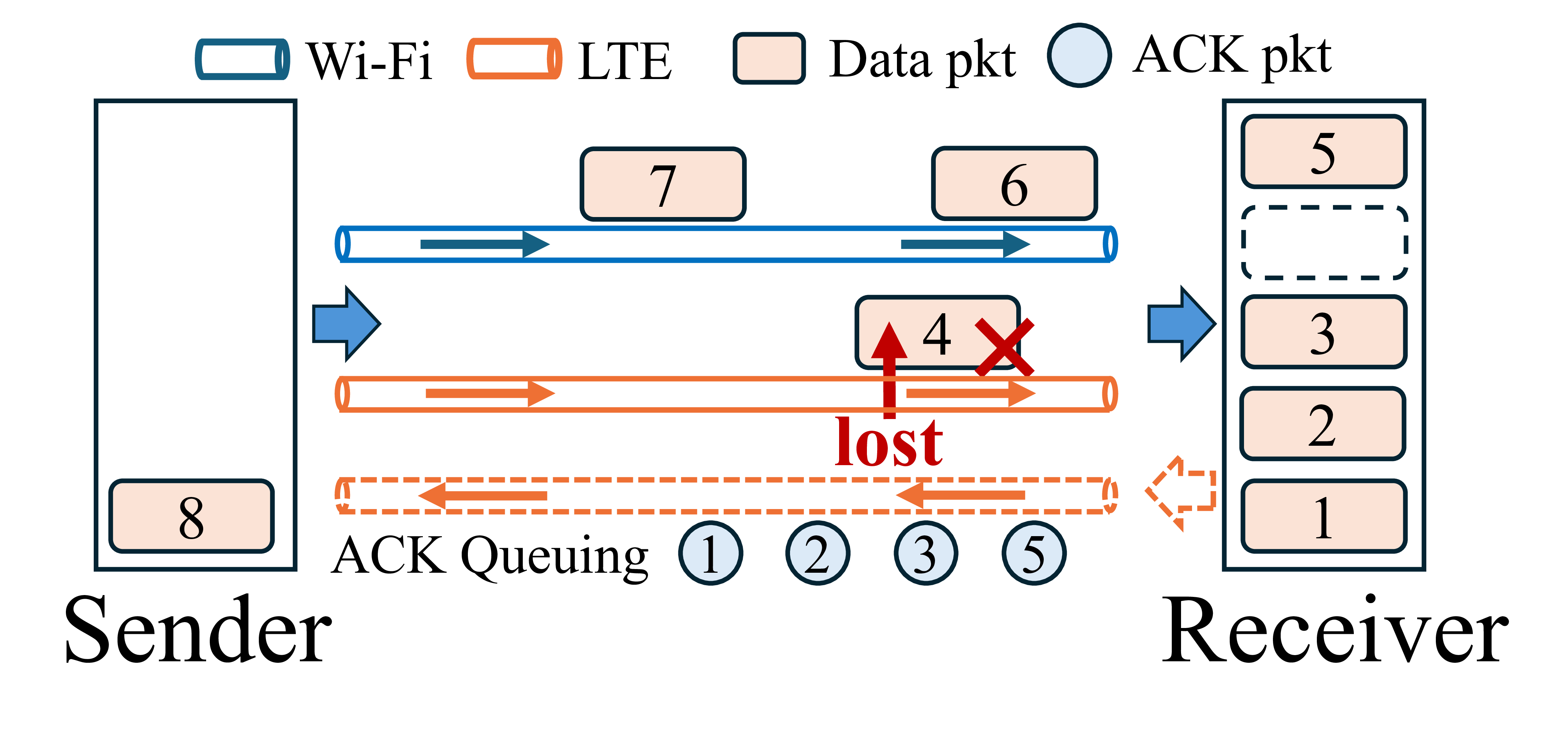}
    \caption{ACK path congestion delays feedback and loss recovery on LTE.}
    \label{fig:fig3b}
\end{subfigure}

\caption{ACK bottlenecks caused by LTE}
\label{fig:fig3}
\end{figure}

\section{Design}

\subsection{Overview}
\label{sec:overview}
CROSS introduces two key components tailored for multipath transmission: client-driven data scheduler and link-state-aware ACK scheduler, which operate on the receiver and sender sides. As illustrated in Fig.~\ref{fig:fig4}, the receiver and sender adopt the following complementary strategies:

\noindent \textbf{Receiver:} The video player proactively initiates two parallel HTTP requests, enabling stream-path assigning at the sender. To guide ACK scheduling, the receiver continuously evaluates the ACK path using QoS metrics in combination with link type characteristics. A two-stage scoring mechanism is used to select the optimal path for each ACK. Additionally, the receiver extracts real-time QoE feedback from the video player and embeds it into ACKs, providing the sender with fine-grained insight into playback conditions.

\noindent \textbf{Sender:} Upon receiving multiple parallel requests from the receiver, the sender assigns each stream in the request to a dedicated path, which ensures that packets belonging to the same request are transmitted over a single path, thereby eliminating cross-path packet reordering and improving in-order delivery efficiency. Moreover, when QoE degradation is detected from receiver feedback, the sender incrementally falls back to the minRTT scheduling to ensure the timely completion of the primary request.

\begin{figure}
    \centering
    \includegraphics[width=0.99\linewidth]{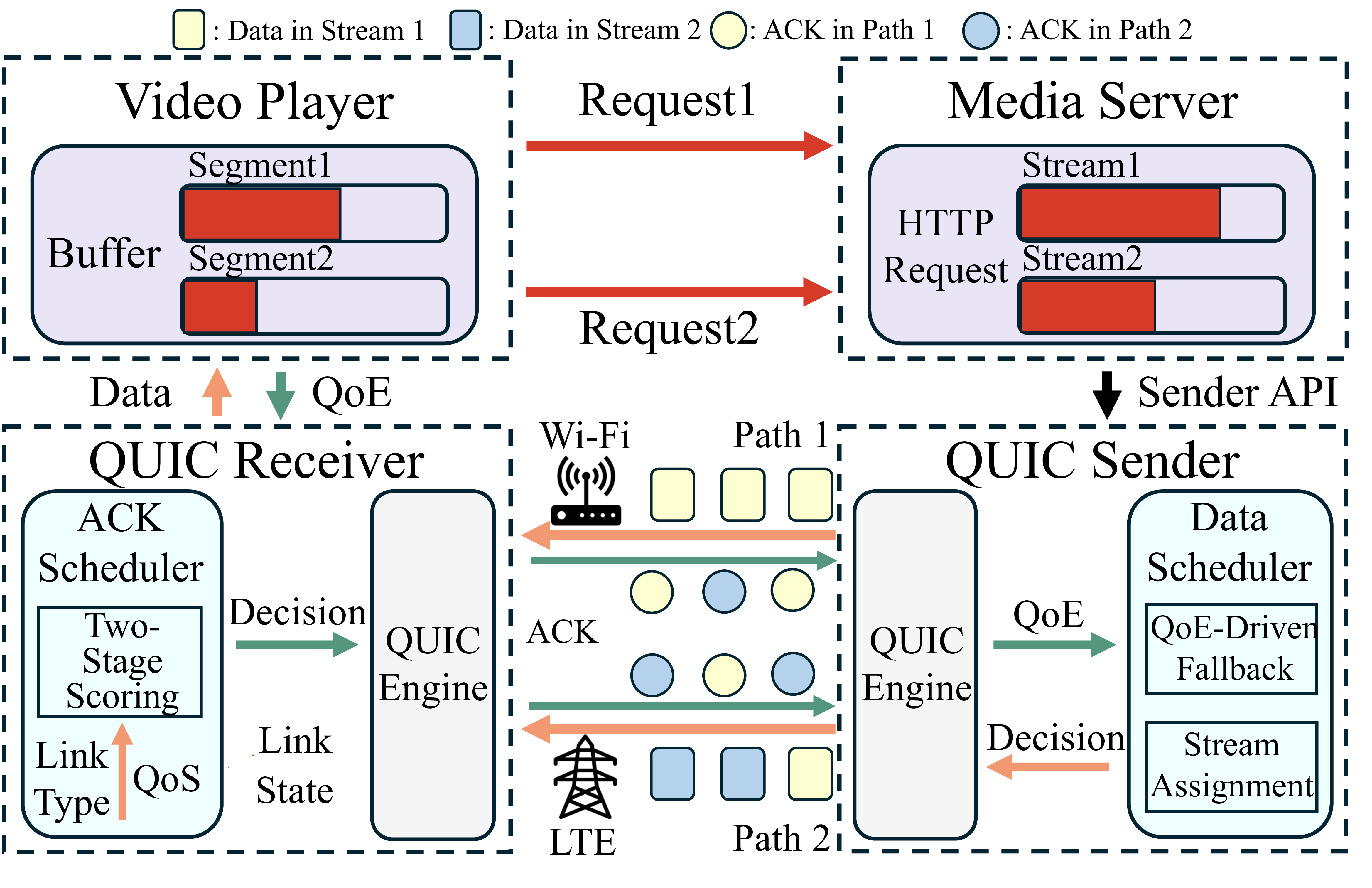}
    \caption{The Overview of CROSS}
    \label{fig:fig4}
\end{figure}

\subsection{Client-Driven Data Scheduler}
\label{sec:data scheduler}

\subsubsection{Stream-Assigned Schedule}

Stream-assigned scheduling repeats four phases:
\textit{(a) Parallel Request:} After parsing the Media Presentation Description (MPD) file, the DASH player\cite{ISOIEC23009-1:2022} issues two concurrent HTTP requests. \footnote{We use DASH only as a common segment-based workload; the method is protocol-agnostic and works unchanged with any segmented streaming.}
\textit{(b) Stream Assigning:} The sender assigns each request to a separate path; all packets of that request follow the assignment.
\textit{(c) Single Stream:} When one request finishes, the sender can utilize all available path resources to send the remaining request.
\textit{(d) New Stream:} Upon FIN, the receiver launches the next request on the freed path, and the system re-enters the stream assigning to continue the scheduling cycle. This design is motivated by two key considerations:

\noindent \textbf{Why issue parallel requests from the receiver?}
Parallel requests maximize coordination between the sender and receiver, enabling best-effort transmission. Specifically: \textit{(a)} Parallel requests provide greater scheduling flexibility at the sender, laying the foundation for stream-path assigning. \textit{(b)} They eliminate idle periods that occur under traditional serial request models, which introduces a gap of one RTT between the end of one request and the start of the next, resulting in suboptimal link utilization. In contrast, the parallel model allows the sender to seamlessly switch to the other active request upon completion, improving bandwidth utilization.

\noindent \textbf{Why assign streams to specific paths?}
Stream-path assignment is essential for preventing cross-path packet reordering. When a single stream is transmitted across different paths, path heterogeneity can cause packet reordering (Fig.~\ref{fig:fig1}). By enforcing a fixed stream-to-path mapping, CROSS ensures that packets within each request are delivered over the same path, which significantly reduces reordering. Moreover, since requests map to independent streams, each can be delivered separately to the application layer without waiting for other streams, further improving transport efficiency.

\subsubsection{QoE-Driven Fallback}
While stream-assigned scheduling increases bandwidth utilization and mitigates reordering, it may lead to suboptimal performance if the assigned path lacks sufficient bandwidth and the playback buffer is close to starvation. In particular, the primary request—i.e., the one the player is currently consuming—may be confined to a single path with insufficient bandwidth, thereby delaying its completion and triggering playback stalls. To address this, CROSS introduces a QoE-driven fallback mechanism. CROSS incrementally falls back to the minRTT-based scheduling when QoE degradation is detected. As illustrated in Fig.~\ref{fig:fig5}, CROSS first estimates the available delivery window for the primary request as $t_{\text{a}} = t_3 - t_1$ and cached playing time $t_{\text{b}} = t_2 - t_1$, where $t_1$ is the current playback timestamp, $t_2$ denotes the timestamp up to which video content has already been buffered, and $t_3$ corresponds to the expected buffered position after the current request completes. The required throughput to meet this deadline is $bw_{\text{need}} = \frac{data}{t_{\text{a}}}$. Given the observed bandwidth of the assigned path ($bw_{\text{path}}$) and the other path ($bw_{\text{other}}$), CROSS computes the fallback ratio $\alpha$ and the buffer compensation factor $\beta$ as:
\begin{equation}
\alpha = \min\left\{1, \beta \cdot \frac{bw_{\text{need}} - bw_{\text{path}}}{bw_{\text{other}}} \right\}, \quad \beta = \frac{t_{\text{a}}}{t_{\text{b}}}.
\end{equation}

\begin{figure}
    \centering
    \includegraphics[width=0.99\linewidth]{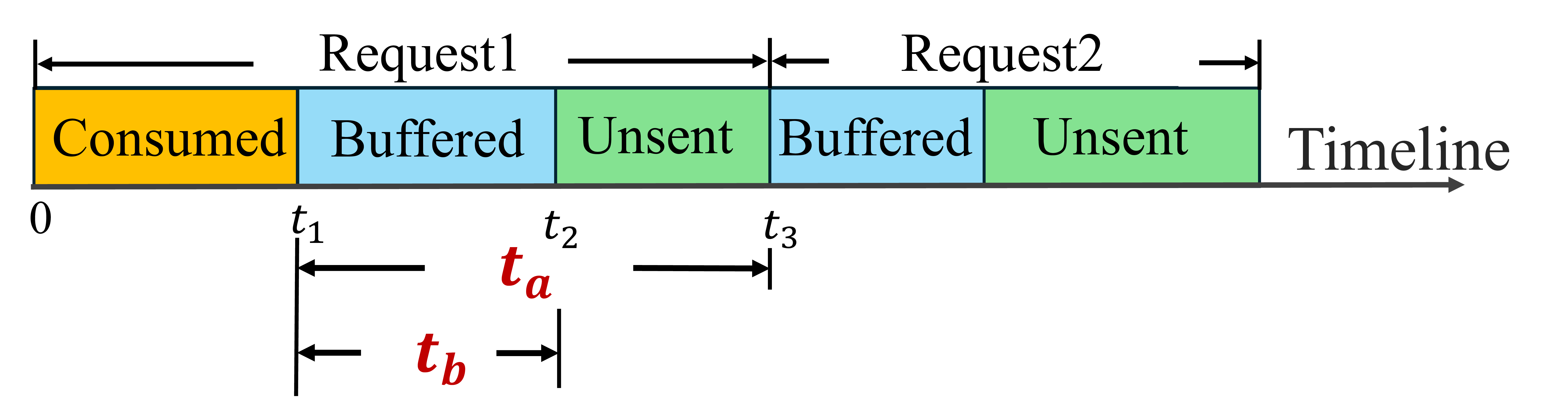}
    \caption{
    Timeline of QoE-driven fallback.
    }
    \label{fig:fig5}
\end{figure}

Here, $\alpha$ is the share of primary-request packets sent via minRTT scheduling, and an equal share of the other request’s traffic is withheld to keep the two paths balanced.

\subsection{Link-State-Aware ACK Scheduler}
\label{sec:ack scheduler}

CROSS adopts a two-stage scoring mechanism that leverages both QoS metrics and link-type characteristics to dynamically select the most suitable path for ACK transmission.

\subsubsection{QoS-Based Path Initial Scoring}

CROSS first evaluates the ACK path delivery capability by three QoS metrics:

\noindent \textbf{Bandwidth ($bw_i$)}: A path with higher available bandwidth is generally more capable of handling ACK traffic without introducing congestion. Paths with greater $bw_i$ are preferred to mitigate feedback delays and reduce queuing effects.

\noindent \textbf{ACK One-Way Delay ($ack\_owd_i$)}:
The one-way delay (OWD) an ACK experiences while traveling back to the sender directly determines feedback timeliness.
Paths with smaller $ack\_owd_i$ are therefore preferred, as they deliver quicker feedback and improve overall responsiveness.

\noindent \textbf{Packet Loss Rate ($p_i$)}: ACKs are sensitive to packet loss; thus, paths with lower packet loss rates are preferred.

CROSS then defines a \textit{Throughput–Latency Score} model that combines effective throughput and responsiveness:

\begin{equation}
G_i = \frac{bw_i}{bw_{\text{max}}}(1 - p_i), \quad
L_i = \frac{ack\_owd_{\text{min}}}{ack\_owd_i}, \quad
C_i = G_i + k \cdot L_i
\end{equation}

\noindent
where
$bw_{\max} = \max_{j}\{bw_j\}$ is the \textit{largest available bandwidth} among all active paths
and
$ack\_owd_{\min} = \min_{j}\{ack\_owd_j\}$ is the \textit{smallest ACK one-way delay} observed.
Here, $G_i$ and $L_i$ represent the normalized goodput and responsiveness of path~$i$, while~$k$ (empirically set to~2) balances bandwidth efficiency and feedback timeliness.
The composite score $C_i$ is then used as the initial priority for ACK scheduling.

\subsubsection{Link-Type-Aware Refinement}

After the initial scoring based on QoS metrics, CROSS further refines path selection by incorporating link-type-specific characteristics. In particular, CROSS defines distinct correction strategies for two representative types of access networks: LTE and Wi-Fi.

\noindent \textbf{LTE (Reverse Bottleneck Link):}
LTE links often exhibit asymmetry between uplink and downlink bandwidths, with the ACK path being more constrained. To capture this, CROSS introduces a bottleneck correction term to penalize ACK path congestion. The refined path score $S_i$ is defined as:

\begin{equation}
S_i = G_i + k L_i - \delta_s \cdot \frac{\text{max}(0, ack\_owd - data\_owd)}{\text{min}(ack\_owd, data\_owd)}
\end{equation}

\noindent
where $ack\_owd$ and $data\_owd$ denote the measured OWD in ACK and data traffic, respectively. A larger value of the correction term indicates a more congested ACK path.

\noindent \textbf{Wi-Fi (Bidirectional Contention Link):} Wi-Fi links carry data and ACK traffic over the same wireless medium. Excessive ACKs may congest the channel and negatively impact data delivery. To address this, CROSS adjusts the score $S_i$ according to the data path queuing delay as follows:

\begin{equation}
S_i = G_i + k L_i - \delta_s \cdot \frac{data\_owd - data\_owd_{\text{min}}}{data\_owd}
\end{equation}

\noindent
where $data\_owd$ is the current OWD of the data path, and $data\_owd_{\text{min}}$ is the historically observed minimum OWD under no queuing. The difference represents the degree of data path congestion. As queuing delay increases, the path's score is penalized to avoid data-ACK contention.

In summary, CROSS performs link-aware refinement by penalizing paths prone to ACK path congestion (e.g., LTE) or data-ACK contention (e.g., Wi-Fi). The tuning parameter $\delta_s$ (empirically set to 0.05) controls the sensitivity of the correction, allowing CROSS to adapt to network conditions and application demands.

\section{Implementation}

\noindent \textbf{OWD Measurement.} CROSS's ACK scheduler relies on accurate estimation of OWD to evaluate link state and detect congestion. However, QUIC does not contain timestamp information, making direct OWD measurement infeasible. To address this, CROSS introduces a lightweight extension: after receiving an ACK, the sender sends an additional frame containing the ACK’s packet number and its current timestamp. The receiver, using the cached timestamp of the original ACK, then derives both data and ACK path OWDs.

Since the sender and receiver clocks may be unsynchronized, raw OWD measurements can be biased. CROSS estimates the clock offset $\Delta_t$ using the minimum observed RTT and the minimum data OWD as follows:
\begin{equation}
\Delta_t = \frac{\text{minRTT}}{2} - data\_owd_{\text{min}},
\end{equation}
where $data\_owd_{\text{min}}$ is the minimum OWD measured at the receiver with clock bias. Theoretically, half of $\text{minRTT}$ approximates the ideal OWD without clock bias\cite{Kim2007OWD}. Thus, $\Delta_t$ serves as an estimate of the clock skew.

\noindent

\begin{figure*}[t]
  \centering
  \begin{minipage}[t]{0.287\textwidth}
    \centering
    \includegraphics[width=\linewidth]{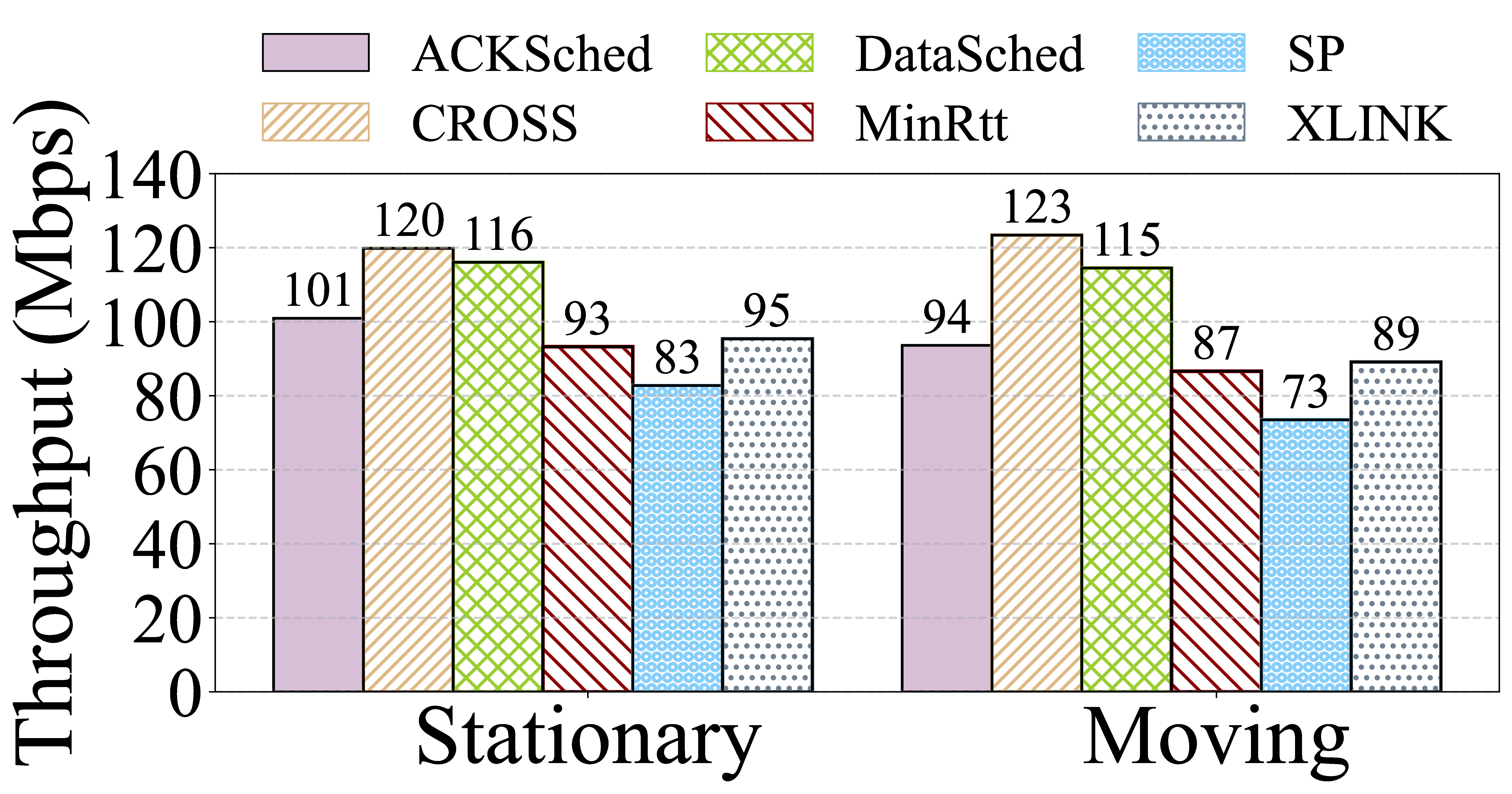}
    \caption{Transport throughput for sequential requests.}
    \label{fig:fig6}
  \end{minipage}\hfill
  \begin{minipage}[t]{0.391\textwidth}
    \centering
    \includegraphics[width=\linewidth]{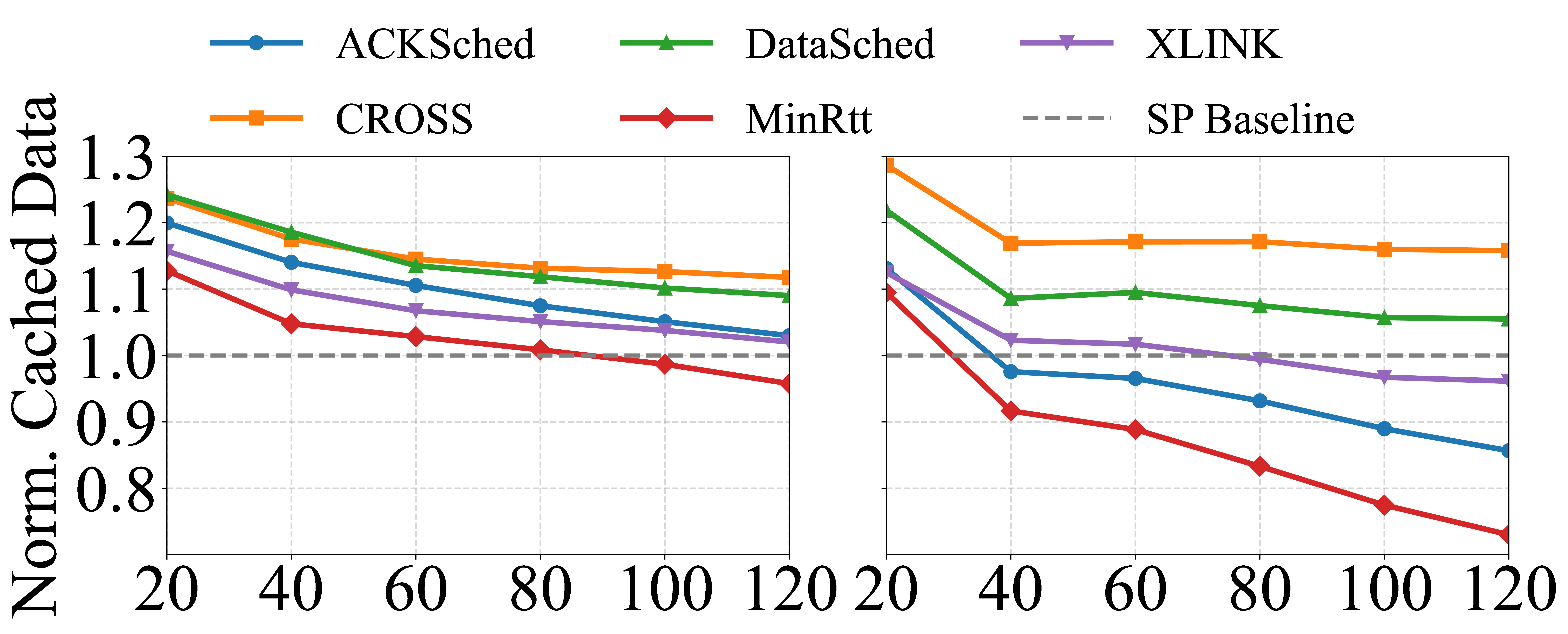}
    \caption{Cached data (relative to SP) in stationary (left) and moving (right) conditions.}
    \label{fig:fig7}
  \end{minipage}\hfill
  \begin{minipage}[t]{0.287\textwidth}
    \centering
    \includegraphics[width=\linewidth]{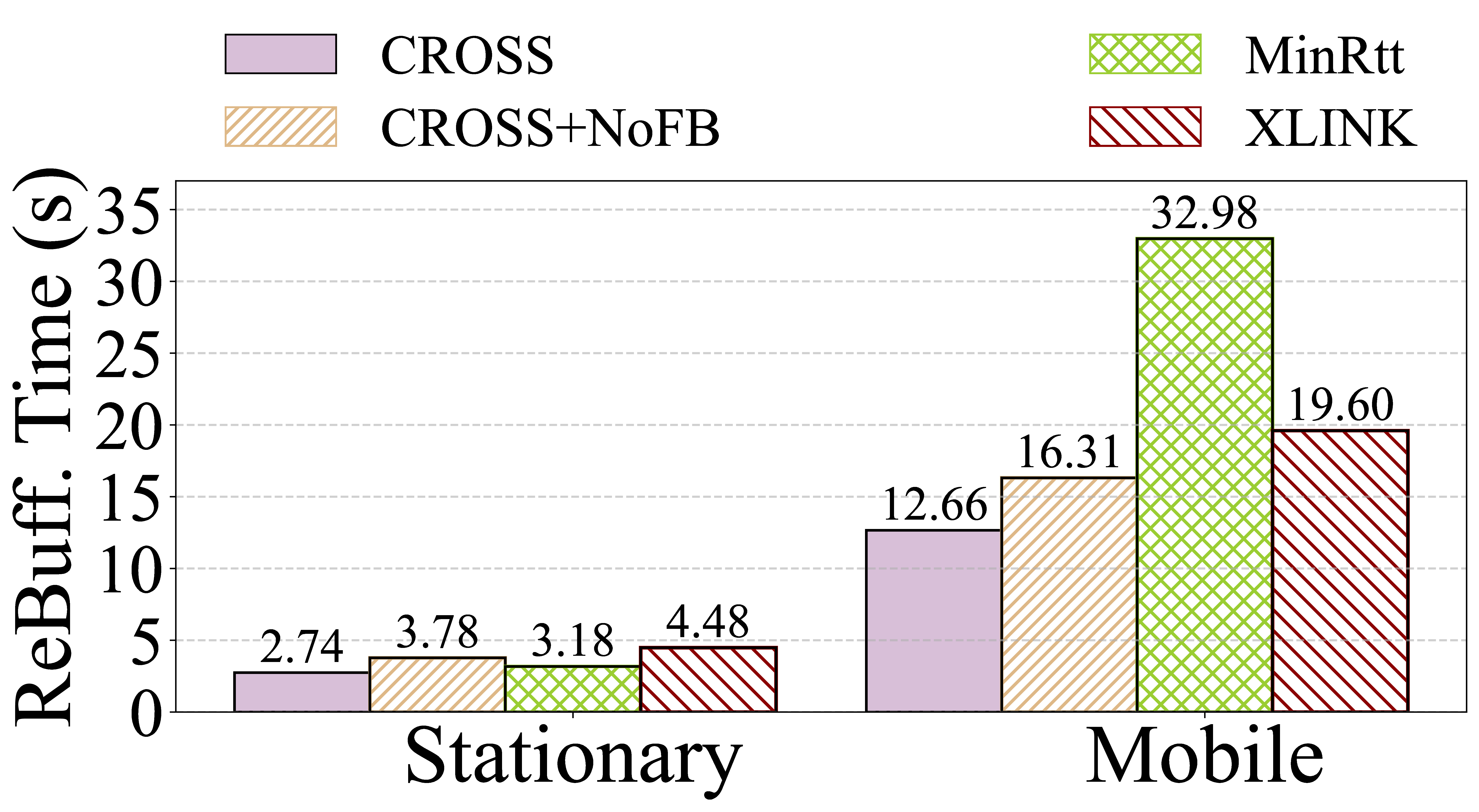}
    \caption{Rebuffering time under bandwidth-limited conditions.}
    \label{fig:fig8}
  \end{minipage}
\end{figure*}

\noindent \textbf{Evaluation Testbed.} We integrate CROSS into the open-source MPQUIC stack \texttt{XQUIC}\cite{xquic}. To emulate video streaming, we build \texttt{XPlayer}, a virtual DASH player atop the \texttt{XQUIC} client. \texttt{XPlayer} parses MPDs and fMP4 headers to locate segment byte ranges, enabling parallel requests and fine-grained per-frame tracking, while a separate thread consumes buffered data in real time to emulate playback.

For evaluation, we integrate CROSS with the \texttt{mpshell}\cite{mpshell} in \texttt{mahimahi}, using real-world LTE and Wi-Fi traces to simulate network conditions. The implementation involves approximately 1000 new lines of C code, with a total codebase modification of around 5000 lines, encompassing both scheduling logic in the protocol stack and player-side extensions.

\section{Evaluation}

\subsection{Setup}

\noindent \textbf{Video Source.}
We use the UHD DASH release of \textit{Tears of Steel}~\cite{tears_of_steel}, with H.264 video in fMP4 segments.

\noindent \textbf{Baselines.}
We compare three QUIC baselines.
\textit{(a) SP} uses a single network path.
\textit{(b) MinRTT} is the default MPQUIC scheduler.
\textit{(c) XLINK} uses native packet reinjection~\cite{zheng2021xlink,xquic}. We allow unlimited reinjection in the last RTT to bound the performance of retransmission-based strategies.

\noindent \textbf{CROSS Variants.}
We also test two ablations.
\textit{(d) DataSched} enables only the client-driven data scheduler.
\textit{(e) ACKSched} enables only the link-state-aware ACK scheduler.

\noindent \textbf{Network Traces.}
Cellular throughput varies across mobility conditions~\cite{qiao2022trace}. We collected 8 Wi-Fi traces (4 stationary and 4 moving, including walking) and 17 LTE traces spanning stationary, walking, driving, and subway conditions. We paired stationary and moving traces to emulate heterogeneous paths.

\subsection{Result}

\noindent
\textbf{Transport Performance:} CROSS demonstrates the best transport performance under the continuous request pattern of video streaming. We measure the end-to-end throughput for transmitting ten 20 MB files under both stationary and moving conditions. As shown in Fig.~\ref{fig:fig6}, CROSS consistently outperforms \textit{XLINK}, increasing throughput by 25\% in stationary and by 38\% in moving scenarios, highlighting CROSS’s superior ability to efficiently utilize available bandwidth. Moreover, both ablated variants, \textit{DataSched} and \textit{ACKSched} outperform \textit{MinRTT}, but remain inferior to CROSS, highlighting the necessity of joint data and ACK scheduling.

\noindent
\textbf{Video Cached Data.} We evaluate the video cached data of each scheme using \texttt{XPlayer}. Fig.~\ref{fig:fig7} shows the normalized cached data (relative to SP) at different playback time points, under both stationary and moving network conditions. CROSS consistently achieves the highest cached levels throughout the session, which is attributed to its superior transport performance. Compared to \textit{XLINK}, CROSS increases video cached data by 20\% and 27\%, demonstrating improved playback performance and user QoE.

\noindent
\textbf{Video Rebuffering Time.} To assess the effectiveness of the QoE-driven fallback mechanism in CROSS, we simulate bandwidth-limited conditions by accelerating the video playback speed to $2.5\times$, thereby increasing the risk of buffer starvation. We compare four schemes: \textit{MinRTT}, \textit{XLINK}, \textit{CROSS}, and \textit{CROSS+NoFB}—a variant of CROSS without the fallback mechanism. As shown in Fig.~\ref{fig:fig8}, CROSS consistently achieves the lowest rebuffering time across both stationary and moving network conditions. Specifically, CROSS reduces rebuffering time by 22\% and 27\% compared to \textit{CROSS+NoFB}, and by 37\% and 52\% compared to \textit{XLINK}, respectively. These gains can be attributed to CROSS’s ability to detect playback stalls and proactively reroute traffic to the primary request via minRTT scheduling, ensuring timely delivery of the primary request and avoiding playback stalls and improving QoE.

\section{Future Work}

\noindent \textbf{Exploring the Interaction Between ACK and Data Scheduling.} Delayed ACKs can skew congestion-window and RTT estimates. We plan to measure how ACK routing affects subsequent data scheduling decisions and how those decisions, in turn, affect the ACK path.

\noindent \textbf{CROSS-based Request Scheduling for Short Video.} A swipe can leave prefetched segments unplayed. APL balances stalls against wasted bandwidth~\cite{zhang2020apl}, and QUTY relates longer startup delays and more rebuffering to lower viewer retention~\cite{zhang2023quty}. We plan to use a lightweight predictor to reorder or cancel pending requests according to which segments the viewer is likely to watch.

\section{Related Work}

\noindent \textbf{Multipath Data Scheduling.}
OTIAS~\cite{sarwar2013mitigating} estimates transmission time to choose a path. BLEST~\cite{ferlin2016blest} and ECF~\cite{lim2017ecf} predict delays to avoid paths that would block delivery. STMS~\cite{shi2018stms} interleaves packets according to path delays, while DEMS~\cite{guo2017accelerating} splits segments to align their arrival. In CROSS, the receiver issues parallel requests and the sender binds each stream to a path.

\noindent \textbf{Multipath ACK Scheduling.}
TACK~\cite{li2020tack} adjusts wireless ACK timing using periodic and byte-counting mechanisms. HACK~\cite{salameh2014hack} and ABC~\cite{landstrom2007reducing} also address feedback on a single path. CROSS chooses among ACK paths according to link conditions.

\noindent \textbf{Multipath Dual-Sided Scheduling.}
XLINK~\cite{zheng2021xlink} uses minRTT for data and ACKs and reinjects data when playback is at risk. CROSS pairs client-driven path assignment with link-state-aware ACK scheduling. In our tests, CROSS improves throughput and reduces rebuffering relative to XLINK.

\noindent \textbf{Video Playback and Edge Delivery.}
Players adapt quality to the viewing context~\cite{deng2024playback} and to individual preferences for bitrate and smooth playback~\cite{qiao2021beyond}. Bitrate changes also correlate with viewer engagement~\cite{qiao2021engagement}. At the edge, SDPush chooses which videos to replicate and in what numbers~\cite{ma2024sdpush}, while KEPC-Push uses content similarity to guide placement~\cite{ye2024kepc}. CROSS schedules each requested segment over the access links.

\section{Conclusion}

We propose CROSS, a dual-sided multipath scheduling framework for high-bandwidth video streaming that tackles two key challenges: cross-path packet reordering and ACK bottlenecks. CROSS introduces a client-driven data scheduler and a link-state-aware ACK scheduler. By assigning requests to fixed paths, it reduces reordering at the source, while its two-stage ACK scheduler ensures efficient and adaptive feedback. Experiments show that CROSS significantly improves throughput and QoE across diverse network conditions.

\section*{Acknowledgments}
This work is supported by the NSFC Projects (No.62202473, No.62441230) and the fund from ByteDance.

\par\endgroup
\clearpage
\balance

\bibliographystyle{ACM-Reference-Format}
\bibliography{reference}

\end{document}